\documentclass[conference]{IEEEtran}
\usepackage{amsmath,amssymb}
\usepackage{graphicx}
\usepackage{booktabs}
\usepackage{cite}
\usepackage{url}
\usepackage{xcolor}
\usepackage[hidelinks]{hyperref}

\newcommand{\km}{\,\mathrm{km}}
\newcommand{\Uir}[1]{U^{\mathrm{ir}}_{\mathrm{#1}}}
\newcommand{\Vir}[1]{V^{\mathrm{ir}}_{\mathrm{#1}}}
\newcommand{\Uwv}[1]{U^{\mathrm{wv}}_{\mathrm{#1}}}
\newcommand{\Vwv}[1]{V^{\mathrm{wv}}_{\mathrm{#1}}}

\usepackage{etoolbox}
\makeatletter
\patchcmd{\abstract}{---}{. }{}{\typeout{ABSTRACT PATCH FAILED}}
\patchcmd{\IEEEkeywords}{---}{. }{}{\typeout{KEYWORDS PATCH FAILED}}
\makeatother

\begin{document}

\title{Identifying Tropical Cyclone Track Equations for the North Indian Ocean from Meteosat-7 Imagery and SINDy}

\author{\IEEEauthorblockN{Naimish Mani B}
\IEEEauthorblockA{naimish@wayhike.com}
\and
\IEEEauthorblockN{Kappagantula Ram Narayan}
\IEEEauthorblockA{ramnarayanbahadur@gmail.com}}
\maketitle

\begin{abstract}
Tropical cyclones in the North Indian Ocean (NIO) often make landfall on densely populated coasts, and so predicting their tracks accurately is of great importance. In this work, we study if a small equation can predict the track of a cyclone 24\,h ahead, by making use of only geostationary satellite imagery and best-track history. We use images from the Meteosat-7 Indian Ocean Data Coverage campaign from 2007 to 2016, and compute the motion of clouds in the infrared and water vapour channels using dense optical flow. This motion is then averaged over concentric rings around the last known position of the storm. Along with a satellite shear proxy, the latitude of the storm and its previous 3\,h motion, these form the inputs to Sparse Identification of Nonlinear Dynamics (SINDy), with candidate functions taken from the beta-and-advection model. We evaluate our models on 26 NIO cyclones using leave-one-cyclone-out cross-validation. When SINDy is fitted on 3\,h steps, it has a mean 24\,h track error of $144\km$. We subsequently fit the same sparse model on the 24\,h error through a differentiable rollout, which brings the error down to $120\km$ (95\% CI: $108$ to $134\km$). This is the lowest among the 32 models we tested, which include persistence, a CLIPER-style regression, kernel methods, tree ensembles and deep neural networks. A dense linear model trained with the same rollout has a similar error, while all the models fitted on 3\,h steps have significantly larger errors (paired storm bootstrap, not adjusted for multiple comparisons). From this, we can infer that the improvement comes from the training objective, and not from the model class. We also find that centring the rings on the future best-track position lowers the error of the 3\,h models by up to $21\km$. This is a look-ahead bias, as the future position is not known when the forecast is made. All our results are hindcasts, in which the satellite inputs at later rollout steps come from images observed along the best track. Hence, they overstate the skill that can be expected in real time.
\end{abstract}


\section{Introduction}\label{sec:intro}

The North Indian Ocean (NIO) sees only a small fraction of the tropical cyclones (TCs) that form around the world. But these cyclones are among the deadliest, as they often make landfall on densely populated and low-lying coasts. The official forecasts for this basin are issued by the India Meteorological Department (IMD). According to the verification statistics published by the IMD, their 24\,h track error has come down from about $155\km$ in 2003 to 2008, to $77\km$ in 2016 to 2020. This improvement is mainly due to guidance from numerical weather prediction (NWP) and multi-model ensembles \cite{kotal2021cps}.

Apart from NWP, various statistical and machine learning methods have also been used to predict cyclone tracks. These range from regression on climatology and persistence (CLIPER), to deep networks trained on reanalysis and satellite fields \cite{giffard2020fused,ruttgers2019gan}, and global machine learning weather models \cite{lam2023graphcast}. Neural models perform well when large archives of data are available. But they are difficult to interpret, and can overfit in basins which have only a few storms. Sparse Identification of Nonlinear Dynamics (SINDy) \cite{brunton2016sindy} takes a different approach. It selects a small number of terms from a library of candidate functions, and gives us an explicit equation that we can read and study directly.

Zhong \emph{et al.} \cite{zhong2024tcsindy} have applied SINDy to predict the track and intensity of TCs in the Western North Pacific and North Atlantic, using four decades of best-track data along with ERA5 reanalysis. In this work, we look at the same problem with much less information. We make use of only the images from one geostationary instrument and the best-track history, without any reanalysis or NWP fields.

We evaluate our models on 26 NIO storms using leave-one-cyclone-out (LOCO) cross-validation. In general, models fitted on 3\,h steps accumulate error when they are iterated up to 24\,h. To address this, we also fit the SINDy coefficients directly on the 24\,h error through a differentiable rollout. We then compare this model with 31 other baseline, statistical, tree-based and neural models under the same rollout protocol. Finally, we study the effect of three changes to our inputs, namely the position on which the satellite features are centred, a larger outer steering radius, and the addition of cloud-top brightness. All our evaluations are perfect-prognosis hindcasts, and we discuss what this means for our results in Section~\ref{sec:limitations}.

\section{Background}\label{sec:background}

The motion of a tropical cyclone is the sum of two parts. The first is the \emph{steering flow}, which is the flow of the surrounding environment averaged over height. The second is a weaker \emph{beta drift} \cite{holland1983motion,chan2005physics}, which arises from the gradient of planetary vorticity and moves the storm towards the north-west at a few metres per second. Statistical-deterministic models write this as
$\mathbf{V}_{\mathrm{track}} = \alpha\mathbf{V}_{850} + (1-\alpha)\mathbf{V}_{250} + \mathbf{V}_{\beta}$
\cite{emanuel2006statistical}, where $\mathbf{V}_{850}$ and $\mathbf{V}_{250}$ are the winds in the lower and upper troposphere respectively. Shan and Yu \cite{shan2020trajectory} have extended this relation by writing the beta drift as an exponential function of the horizontal shear of the steering flow:
\begin{equation}
  \dot x = U - W_\beta\bigl[1 + e^{\gamma\sigma}\bigr],\qquad
  \dot y = V + W_\beta\bigl[1 + e^{\gamma\sigma}\bigr].
  \label{eq:shear-beta}
\end{equation}
Here, $U$ and $V$ are the zonal and meridional components of the steering flow, $\sigma = \partial_y U + \partial_x V$ is the horizontal shear, $W_\beta$ is a drift speed, and $\gamma$ is an empirical constant.

We choose our candidate functions in accordance with Equation~\eqref{eq:shear-beta}. They include the steering flow at two levels, a constant drift, a latitude term to account for the Coriolis effect and beta drift, and exponentials of a shear proxy. Since geostationary radiometers do not measure wind, we cannot obtain the steering flow directly. However, by tracking the features of clouds in infrared (IR) and water vapour (WV) images, we can estimate the motion of the troposphere at different levels. The WV images mainly show the flow in the middle and upper troposphere \cite{velden1997wv}.

SINDy \cite{brunton2016sindy} fits a sparse model of the form $\dot{\mathbf{X}} \approx \boldsymbol{\Theta}(\mathbf{X})\boldsymbol{\Xi}$. Here, $\mathbf{X}$ is the state vector, $\dot{\mathbf{X}}$ is its time derivative or discrete increment, $\boldsymbol{\Theta}(\mathbf{X})$ contains the $p$ candidate functions, and $\boldsymbol{\Xi}$ is a sparse coefficient matrix. The coefficients are found using sequentially thresholded least squares (STLSQ), which alternates between fitting the model by least squares and removing the coefficients that are smaller than a threshold $\tau$. Our implementation also adds a small ridge penalty to each fit. Ensemble SINDy (E-SINDy) combines the fits from many bootstrap resamples of the data, so that the selection of terms is more robust to noise \cite{fasel2022esindy}.

\section{Data and Feature Extraction}\label{sec:data}

\subsection{Best-Track and Geostationary Satellite Data}

\begin{figure}[t]
  \centering
  \includegraphics[width=\columnwidth]{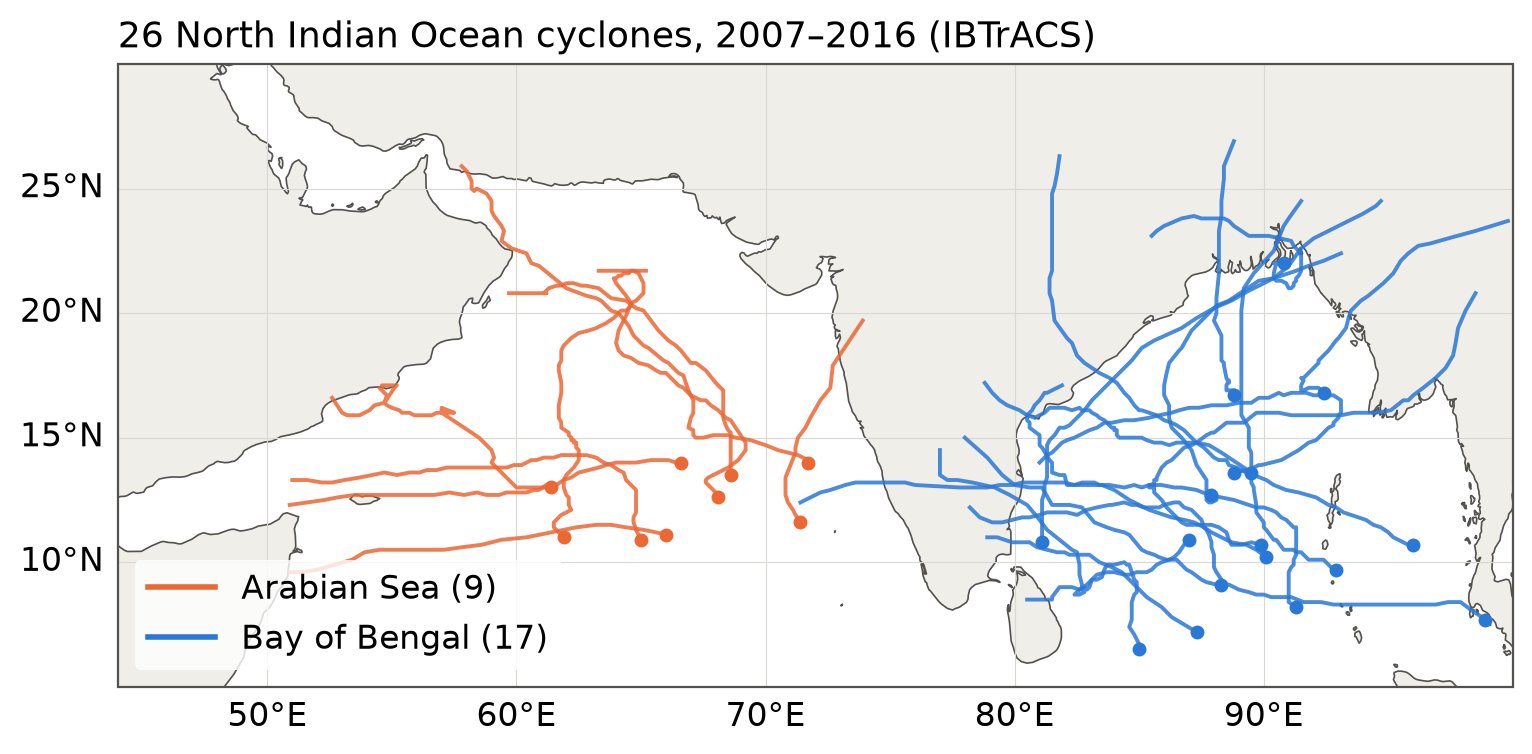}
  \caption{IBTrACS best tracks of the 26 named North Indian Ocean cyclones from 2007 to 2016, grouped into Arabian Sea (9) and Bay of Bengal (17) storms. Filled circles mark genesis.}
  \label{fig:tracks}
\end{figure}

The positions of the storms are taken from the International Best Track Archive for Climate Stewardship (IBTrACS v04r01) \cite{knapp2010ibtracs}, which are available every 3\,h. We make use of 26 named NIO cyclones from 2007 to 2016, with 9 in the Arabian Sea and 17 in the Bay of Bengal (Fig.~\ref{fig:tracks}). These are a subset of all the named NIO storms in this period. The positions in IBTrACS are given to $0.1^\circ$, which is about $11\km$. This is a large fraction of the distance a storm typically covers in 3\,h ($15$ to $25\km$).

The images are taken from the Meteosat-7 Indian Ocean Data Coverage (IODC) mission, which provided full-disk MVIRI images every half hour until 2017. We use 14{,}527 frames for the 26 storms. Of the available channels, we keep only IR ($10.5$ to $12.5\,\mu\mathrm{m}$) and WV ($5.7$ to $7.1\,\mu\mathrm{m}$), as these are available during both day and night. We then crop a window of $1280\times 1280$ pixels covering the NIO from each $2500\times 2500$ pixel disk, and geolocate it using the Meteosat-7 geostationary projection.

\subsection{Optical-Flow Steering, Shear, and Brightness Proxies}\label{sec:features}

To predict the displacement of a storm over a 3 hour timestep, we compute the dense iterative Lucas-Kanade optical flow \cite{vanderwalt2014skimage} between the images at $t-6$\,h and $t-3$\,h. This is done separately for the IR and WV images. By doing so, we ensure that all our inputs come from before the interval that we predict.

\begin{figure}[t]
  \centering
  \includegraphics[width=0.62\columnwidth]{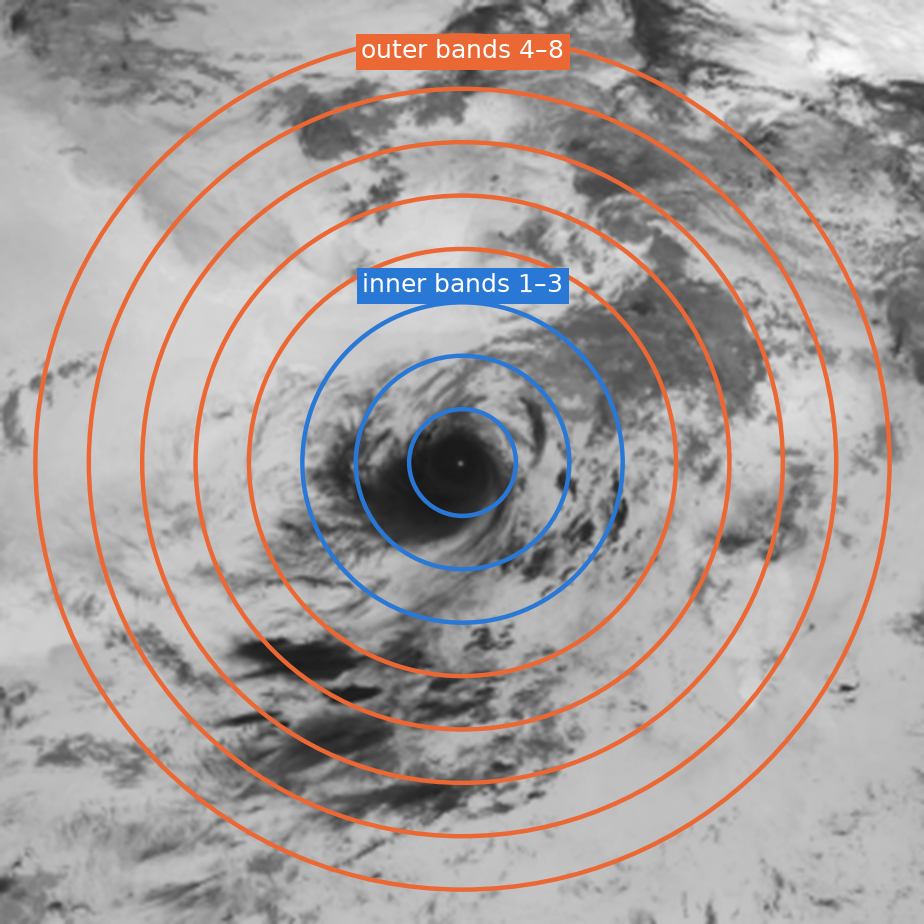}
  \caption{Concentric great-circle rings, each $0.5^\circ$ wide, on a Meteosat-7 IR image (the rings are labelled as bands in the image). Inner rings 1 to 3 ($0^\circ$ to $1.5^\circ$, blue) sample the storm core. Outer rings 4 to 8 ($1.5^\circ$ to $4^\circ$, orange) sample the environment around the storm.}
  \label{fig:annuli}
\end{figure}

We then average the flow vectors over concentric great-circle rings (annuli), each $0.5^\circ$ wide, as shown in Fig.~\ref{fig:annuli}. The rings are centred on the position of the IBTrACS at $t-3$\,h, which is the last known position when the forecast is made. Rings 1 to 3 ($0^\circ$ to $1.5^\circ$) form an \emph{inner} region, where the circulation of the vortex is dominant. Rings 4 to 8 ($1.5^\circ$ to $4^\circ$) form an \emph{outer} region, which samples the steering flow of the environment. The mean eastward and northward displacements in the image plane are calculated for each region. This gives us four IR components ($\Uir{in}, \Vir{in}, \Uir{out}, \Vir{out}$) and four WV components ($\Uwv{in}, \Vwv{in}, \Uwv{out}, \Vwv{out}$).

We do not have the values of the shear term in \eqref{eq:shear-beta} directly, and so we substitute it with two proxies computed from the images, $S^{\mathrm{ir}}$ and $S^{\mathrm{wv}}$. Each proxy is the mean of $\arctan(-\Delta V_k / \Delta U_k)$ over the adjacent pairs of rings 1 to 8 ($0^\circ$ to $4^\circ$), where $\Delta U_k$ and $\Delta V_k$ are the differences in zonal and meridional flow between adjacent rings. As this ratio has heavy tails, the $\arctan$ function is used to keep it bounded. It is to be noted that this proxy measures the direction in which the mean flow changes from ring to ring, and not $\sigma$ itself.

For a separate ablation study, we also extract eight proxies for cloud-top brightness temperature from the frame at $t-3$\,h. These are the mean IR and WV pixel values in the inner and outer regions, and the east-west and north-south differences in IR and WV within $2^\circ$. The archived PNG images are not calibrated, and so these values are 8-bit counts and not brightness temperatures.

Since the previous motion of the storm is one of our inputs, we keep only those steps where both the target step and the previous step are exactly 3\,h long. With this, we get 1{,}122 steps of 3\,h from the 1{,}286 positions in IBTrACS.

\section{Methodology}\label{sec:method}

\subsection{State Representation and Candidate Library}

Let $\mathbf{p}_n = (\lambda_n, \phi_n)^\top$ be the longitude and latitude of the storm in degrees at step $n$. We aim to predict the displacements over the next 3\,h, given by $\Delta\lambda_n = \lambda_{n+1} - \lambda_n$ and $\Delta\phi_n = \phi_{n+1} - \phi_n$. To do this, we define a state with 13 variables. These are the eight steering proxies, the two shear proxies ($S^{\mathrm{ir}}, S^{\mathrm{wv}}$), $\sin\phi_n$, and the previous motion $(\Delta\lambda_{n-1}, \Delta\phi_{n-1})$. The $\sin\phi_n$ term is included as the Coriolis parameter and beta drift both depend on latitude. All the variables are standardised to zero mean and unit variance, using the statistics of the training fold.

The candidate library $\boldsymbol{\Theta}$ consists of a constant, the 13 standardised linear terms, and the exponentials $\exp(S^{\mathrm{ir}})$ and $\exp(S^{\mathrm{wv}})$. The standardised shear is clipped to $[-5, 5]$ before taking the exponential. This gives us $p = 16$ functions per equation, and 32 candidate terms in total. We refer to the model that fits $\boldsymbol{\Xi} \in \mathbb{R}^{16 \times 2}$ on the 3\,h displacements using STLSQ (ridge parameter $10^{-3}$) as \emph{one-step SINDy}. The threshold $\tau = 0.02$ was chosen from a LOCO sweep that compared sparsity with accuracy. The intercepts are never removed by STLSQ.

\subsection{Differentiable Rollout Training}

To forecast 24\,h ahead, we iterate the model over eight steps of 3\,h each ($k = 0, \dots, 7$):
\begin{equation}
  \hat{\mathbf{p}}_{n+k+1} = \hat{\mathbf{p}}_{n+k} +
  \boldsymbol{\Theta}\bigl(\mathbf{s}_{n+k},\widehat{\Delta\mathbf{p}}_{n+k-1},
  \sin\hat\phi_{n+k}\bigr)\boldsymbol{\Xi}.
  \label{eq:rollout}
\end{equation}
Here, $\mathbf{s}_{n+k}$ holds the 10 steering and shear proxies obtained from the satellite. The previous displacement $\widehat{\Delta\mathbf{p}}_{n+k-1}$ and $\sin\hat\phi_{n+k}$ are taken from the predictions of the model itself, and so the errors made in each step add up over the course of the 24\,h forecast. For $k \ge 1$, $\mathbf{s}_{n+k}$ is computed from observed images centred on the best track. This applies to all the models that use satellite inputs, and is discussed further in Section~\ref{sec:limitations}.

We implement \eqref{eq:rollout} in PyTorch \cite{paszke2019pytorch}, and minimise the following multi-step loss over all the valid starting points $j$ in the training set:
\begin{equation}
  \mathcal{L}(\boldsymbol{\Xi}) = \frac{\sum_{j}\sum_{k=1}^{8} m_{jk}\,
  d\bigl(\hat{\mathbf{p}}_{j,k},\mathbf{p}_{j,k}\bigr)^2}{\sum_{j,k} m_{jk}}
  + \rho\bigl\|\boldsymbol{\Xi}-\boldsymbol{\Xi}_{\mathrm{ref}}\bigr\|_2^2.
  \label{eq:rollout-loss}
\end{equation}
Here, $m_{jk} \in \{0,1\}$ masks out the lead times after the track has ended, and $d(\cdot,\cdot)$ is the distance in km on the local tangent plane. The last term is a weak ridge penalty ($\rho = 1$, with $d$ in km and $\boldsymbol{\Xi}$ in degrees per 3\,h), which keeps $\boldsymbol{\Xi}$ close to $\boldsymbol{\Xi}_{\mathrm{ref}}$, the coefficients at the start of each optimisation. We make use of L-BFGS with a strong-Wolfe line search for up to 300 iterations.

We call the resulting model \emph{rollout SINDy}. It starts from the dense one-step ridge solution, and then alternates between minimising the rollout loss and hard thresholding at $\tau = 0.02$, for up to six cycles. The intercepts are always kept. In this way, the 24\,h loss is used both to select the terms and to set their values. We also evaluate two variants of this model. The \emph{fixed-terms} model only refits the terms that were already selected by one-step SINDy, while the \emph{rollout linear model} uses all 32 terms without any thresholding.

\subsection{Evaluation Protocol and Benchmark Baselines}

All the models are evaluated using the same LOCO cross-validation with 26 folds. For each cyclone that is held out, we use only the other 25 storms for scaling the features, fitting the model and creating the splits for early stopping. We start a forecast from every valid 3\,h position of the held-out storm, which gives us a total of 916 forecasts of 24\,h. The models are compared using the mean great-circle track error at 24\,h.

We calculate confidence intervals using a bootstrap over storms with 2{,}000 resamples. To compare two models, we use a paired bootstrap over storms with 4{,}000 resamples \cite{efron1993bootstrap}, and call the difference significant when its 95\% interval does not include zero. These intervals are not adjusted for multiple comparisons.

In total, we evaluate 32 models, all of which use the same rollout code. Three of these are the rollout-trained models described above, 26 are \emph{one-step} models fitted on 3\,h steps, and the remaining three are consensus averages. The one-step models are as follows:
\begin{enumerate}
\item Baselines (2): persistence, and a CLIPER-style linear regression on position, harmonic day of year and the previous 12\,h of motion.
\item Sparse regression (2): one-step SINDy and bagged E-SINDy.
\item Statistical (6): OLS, ridge, LASSO, $k$-NN, RBF SVR and an ARD Gaussian process (GP) \cite{pedregosa2011sklearn}.
\item Tree ensembles (6): random forest, XGBoost and LightGBM, each with two input sets.
\item Neural (10): 5-seed ensembles of MLP, LSTM, GRU, TCN and Transformer models, each with two input sets.
\end{enumerate}
The first input set has the 13 engineered inputs described earlier, and the second has 49 raw inputs. The raw inputs consist of the 32 ring flows from rings 1 to 8, the 14 shears between adjacent rings, $\sin\phi$ and the previous motion. The neural models are trained using AdamW, with early stopping on 20\% of the training storms, and the sequence models look at the previous 12\,h of inputs. Two of the consensus models are equal-weight averages of the GRU with either one-step SINDy or rollout SINDy. The third is an equal-weight average of six model families, namely SINDy, ridge, SVR, LightGBM, MLP and GRU.

The hyper-parameters are chosen once, through a grid search with 5-fold CV grouped by storm over all 26 storms, and the same values are then used in every LOCO fold. As this tuning is not nested, the errors of all the models are probably slightly lower than they should be. The SINDy fits take only a few seconds on a single workstation GPU, while the full benchmark takes about 30\,min.

\section{Results}\label{sec:results}

\subsection{Discovered Track Equations}

When one-step SINDy is fitted on all 26 storms, it keeps 9 of the 32 terms. The equations are given below, with the displacements in degrees per 3\,h and the predictors standardised:
\begin{align}
\Delta\lambda &= -0.138 + 0.021\Uir{in} + 0.038\Uir{out} - 0.041\Uwv{in} \nonumber\\
              &\quad + 0.031\Uwv{out} + 0.223\Delta\lambda_{\mathrm{prev}}, \label{eq:onestep-lon}\\
\Delta\phi    &= +0.143 + 0.026\Delta\lambda_{\mathrm{prev}} + 0.140\Delta\phi_{\mathrm{prev}}.
               \label{eq:onestep-lat}
\end{align}
The intercepts ($-0.138^\circ$ in longitude and $+0.143^\circ$ in latitude per 3\,h) give the mean motion of the storms in our sample, which is towards the north-west. STLSQ removes the shear proxies, their exponentials and $\sin\phi$. From this, we can infer that our shear proxy carries little information about the track. Apart from the intercept, Equation~\eqref{eq:onestep-lat} contains only the previous motion of the storm.

Rollout SINDy keeps 15 of the 32 terms:
\begin{align}
\Delta\lambda &= -0.138 - 0.026\Vir{in} + 0.101\Uir{out} - 0.028\Uwv{out} \nonumber\\
              &\quad + 0.208\Delta\lambda_{\mathrm{prev}} + 0.028\Delta\phi_{\mathrm{prev}}, \label{eq:roll-lon}\\
\Delta\phi    &= +0.143 + 0.029\Uir{in} + 0.044\Vir{in} - 0.030\Uir{out} \nonumber\\
              &\quad + 0.051\Vir{out} - 0.023\Uwv{in} - 0.029\Vwv{in} \nonumber\\
              &\quad + 0.053\Delta\lambda_{\mathrm{prev}} + 0.128\Delta\phi_{\mathrm{prev}}. \label{eq:roll-lat}
\end{align}
Neither of the models keeps an exponential term, and so both of them are sparse linear autoregressive models with satellite inputs. In rollout SINDy, the largest steering coefficient belongs to the zonal IR flow in the outer region ($\Uir{out}$). At $+0.101$, it is 2.7 times its value in the one-step model. This agrees with our understanding that a cyclone is steered by the flow of its environment, and not by its inner vortex.

We can also see that Equation~\eqref{eq:roll-lat} contains both zonal and meridional steering terms, such as $\Vir{in}$ and $\Vir{out}$, whereas the one-step fit for $\Delta\phi$ used only the previous motion. This is probably because the multi-step loss rewards inputs that can predict a change in direction. However, the four zonal flow proxies are strongly correlated with each other ($r = 0.82$ to $0.93$), and so are the four meridional proxies ($r = 0.79$ to $0.91$). Hence, we do not interpret the individual coefficients, including the negative WV coefficients, as separate physical effects.

\subsection{Benchmark Comparison}

At 3\,h, almost all the models have errors between $18$ and $20\km$ (Table~\ref{tab:benchmark}). This is much larger than the error of about $5\km$ that comes from rounding the positions to $0.1^\circ$. So, the models probably share other sources of error, such as the uncertainty in the best-track positions.

One-step SINDy has an $R^2$ of $0.74$ for $\Delta\lambda$ and $0.49$ for $\Delta\phi$, with a 3\,h error of $18.8\km$. In comparison, persistence has an $R^2$ of $0.71$ and $0.41$, with an error of $19.2\km$. When only the satellite steering terms are used, the $R^2$ drops to $0.42$ and $0.20$, and the error rises to $26.9\km$. It is also important to note that a low error at 3\,h does not guarantee a low error at 24\,h. For example, the CLIPER-style regression has one of the lowest 3\,h errors ($18.0\km$), but its error at 24\,h is $145.4\km$.

\begin{table}[t]
  \centering
  \caption{LOCO mean track error (km) for 26 NIO cyclones, with rings centred on the last known position. 22 of the 32 models are shown. The labels (13) and (49) denote the engineered and raw input sets respectively.}
  \label{tab:benchmark}
  \footnotesize
  \setlength{\tabcolsep}{3.5pt}
  \begin{tabular}{@{}lrrrc@{}}
    \toprule
    Model & 3\,h & 6\,h & 24\,h & 24\,h 95\% CI \\
    \midrule
    \textbf{Rollout SINDy (ours)} & 19.6 & 35.3 & \textbf{120.3} & 108 to 134 \\
    Rollout linear, 32 terms             & 20.1 & 35.9 & 121.4 & 110 to 134 \\
    Rollout SINDy + GRU consensus        & 18.2 & 32.5 & 122.2 & 109 to 136 \\
    One-step SINDy + GRU consensus       & 18.0 & 32.4 & 131.1 & 119 to 145 \\
    Rollout SINDy, fixed terms           & 18.9 & 34.6 & 131.7 & 120 to 145 \\
    OLS (13)                             & 18.7 & 34.2 & 133.3 & 122 to 147 \\
    Six-family consensus                 & 18.3 & 33.4 & 133.5 & 120 to 148 \\
    GRU (13)                             & 18.4 & 33.0 & 134.9 & 120 to 151 \\
    TCN (13)                             & 18.7 & 33.5 & 135.1 & 122 to 149 \\
    LSTM (13)                            & 18.8 & 33.7 & 135.2 & 120 to 152 \\
    MLP (13)                             & 19.2 & 35.5 & 139.9 & 127 to 155 \\
    Transformer (13)                     & 18.7 & 34.1 & 141.3 & 126 to 157 \\
    One-step SINDy                       & 18.8 & 34.7 & 143.9 & 132 to 160 \\
    LightGBM (49)                        & 19.2 & 35.3 & 144.2 & 129 to 161 \\
    Gaussian process (13)                & 19.2 & 35.0 & 144.3 & 126 to 163 \\
    CLIPER-style regression              & 18.0 & 32.9 & 145.4 & 134 to 157 \\
    Random forest (13)                   & 19.5 & 35.6 & 146.4 & 132 to 162 \\
    SVR, RBF (13)                        & 20.1 & 37.4 & 146.7 & 131 to 165 \\
    One-step E-SINDy                     & 18.9 & 35.4 & 152.3 & 139 to 171 \\
    $k$-NN (13)                          & 22.3 & 42.4 & 154.8 & 140 to 175 \\
    XGBoost (13)                         & 19.2 & 35.4 & 161.8 & 138 to 186 \\
    Persistence                          & 19.2 & 36.7 & 162.6 & 148 to 179 \\
    \bottomrule
  \end{tabular}
\end{table}

\begin{figure}[t]
  \centering
  \includegraphics[width=\columnwidth]{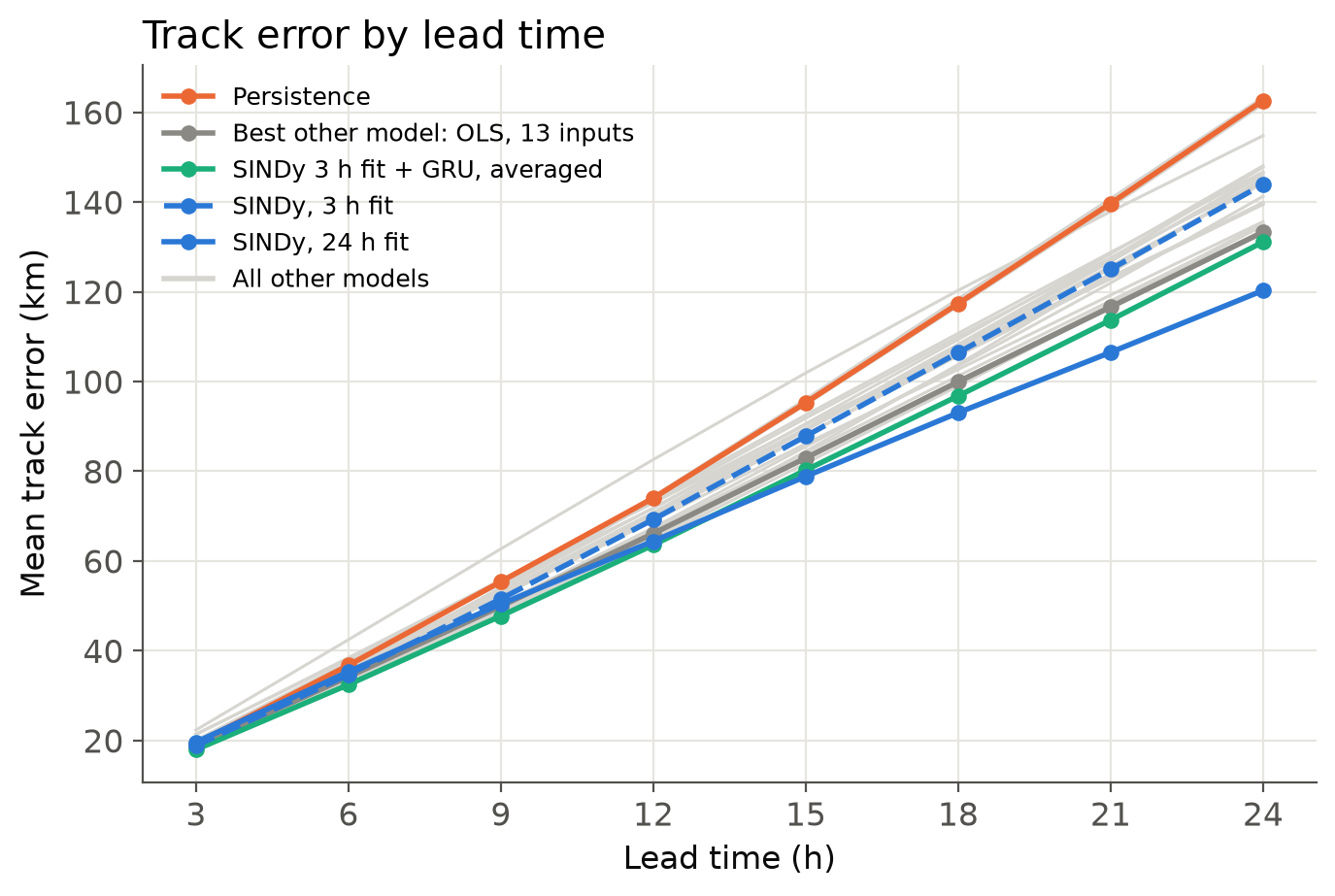}
  \caption{Mean LOCO track error against lead time for rollout SINDy (solid blue, labelled 24\,h fit), one-step SINDy (dashed blue, labelled 3\,h fit), one-step SINDy + GRU consensus (green), OLS (dark grey), persistence (orange) and other models (light grey).}
  \label{fig:leadtime}
\end{figure}

Rollout SINDy has the lowest 24\,h error of the 32 models, at $120.3\km$ (Fig.~\ref{fig:leadtime}). This is $24\km$ lower than one-step SINDy (paired 95\% CI: $-33$ to $-15\km$) and $42\km$ lower than persistence. It performs significantly better than 29 of the 31 other models, without adjusting for multiple comparisons, though for the GRU and the LSTM the interval only just excludes zero. The two models from which it is not significantly different are the rollout linear model ($121\km$) and the rollout SINDy + GRU consensus ($122\km$).

Among the models without rollout training, the best ones have errors of $131$ to $135\km$. These are the one-step SINDy + GRU consensus, OLS, and the GRU, TCN and LSTM ensembles, all of which are fitted on 3\,h steps. Hence, this comparison mainly shows us the effect of rollout training, and not the effect of choosing SINDy as the model class.

We can draw three more conclusions from Table~\ref{tab:benchmark}. First, every neural ensemble has a larger 24\,h error with the 49 raw inputs than with the 13 engineered inputs. This is probably because 25 training storms are too few to fit 49 inputs. Second, rollout SINDy is as accurate as the rollout linear model, even though the latter uses all 32 terms. Bagging, on the other hand, does not help, as E-SINDy significantly increases the 24\,h error of one-step SINDy by about $8\km$. Third, the fixed-terms model brings the error down from $144$ to $132\km$, which is about half of the total improvement. The error comes down to $120\km$ only when the rollout loss is also used to select the terms.

\begin{figure}[t]
  \centering
  \includegraphics[width=0.9\columnwidth]{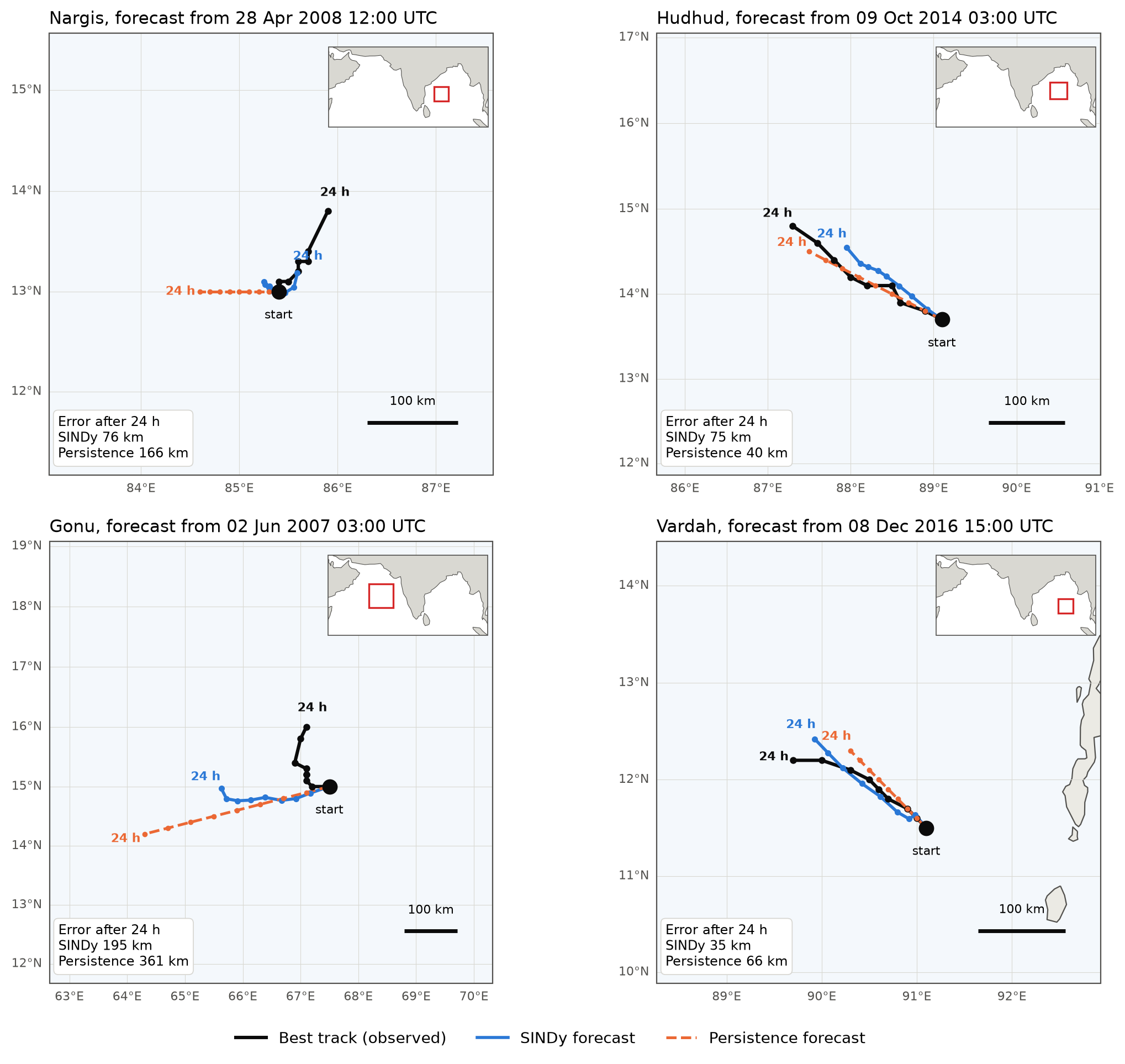}
  \caption{Example 24\,h LOCO hindcasts for held-out NIO storms, showing the IBTrACS best track (black), rollout SINDy (blue) and persistence (orange).}
  \label{fig:rollouts}
\end{figure}

Some example hindcasts are given in Fig.~\ref{fig:rollouts}. For storms that recurve or slow down, such as Nargis and Gonu, the steering terms turn the SINDy tracks towards the observed turns, while persistence overshoots them. But the errors are still large when the storm recurves sharply. For storms that move steadily towards the west, such as Vardah and Hudhud, both SINDy and persistence stay close to the best track.

\subsection{Sensitivity Analyses and Ablations}

In our first test, we study what happens when the rings are centred on the verifying position, which is the best-track position at the end of the step being predicted. We call this the \emph{non-causal} run. Our baseline is the \emph{causal} run, where the rings are centred on the last known position. Both runs make use of the same images from $t-6$\,h and $t-3$\,h. Since the verifying position is not known when the forecast is made, the non-causal run has a look-ahead bias.

The results are given in Table~\ref{tab:leak}. Persistence and the CLIPER-style model do not use any satellite inputs, and their errors change by only about $1\km$. This small change is present because the two runs use different feature datasets (one from full-disk images and the other from cropped images), and so their samples are slightly different. For the one-step satellite models, the non-causal error is lower by $8$ to $21\km$. For example, the errors of one-step SINDy and the GP drop from about $144$ to $123\km$. The error of rollout SINDy drops by $8\km$ (from $120$ to $112\km$), and those of OLS and the GRU change by a similar amount. From this, we can conclude that satellite features centred on the storm must always use the last known position.

\begin{table}[t]
  \centering
  \caption{Mean 24\,h error (km) with rings centred on the verifying position (non-causal) and on the last known position (causal).}
  \label{tab:leak}
  \footnotesize
  \begin{tabular}{@{}lrrr@{}}
    \toprule
    Model & Non-causal & Causal & Difference \\
    \midrule
    Rollout SINDy               & 111.9 & 120.3 & $+8.4$ \\
    Rollout SINDy + GRU         & 112.6 & 122.2 & $+9.6$ \\
    One-step SINDy + GRU        & 118.7 & 131.1 & $+12.4$ \\
    OLS                         & 124.9 & 133.3 & $+8.4$ \\
    GRU                         & 125.2 & 134.9 & $+9.7$ \\
    One-step SINDy              & 123.1 & 143.9 & $+20.8$ \\
    Gaussian process            & 123.6 & 144.3 & $+20.7$ \\
    CLIPER-style (no satellite) & 144.0 & 145.4 & $+1.4$ \\
    Persistence                 & 161.6 & 162.6 & $+1.0$ \\
    \bottomrule
  \end{tabular}
\end{table}

In our second test, we extend the outer region from rings 4 to 8 ($1.5^\circ$ to $4^\circ$) up to ring 14 ($1.5^\circ$ to $7^\circ$), without changing the shear proxies. The error of rollout SINDy changes by less than $0.5\km$ (from $120.3$ to $119.9\km$). So, most of the steering information that the model obtains from optical flow lies within about $4^\circ$ of the centre of the storm.

\begin{figure}[t]
  \centering
  \includegraphics[width=0.78\columnwidth]{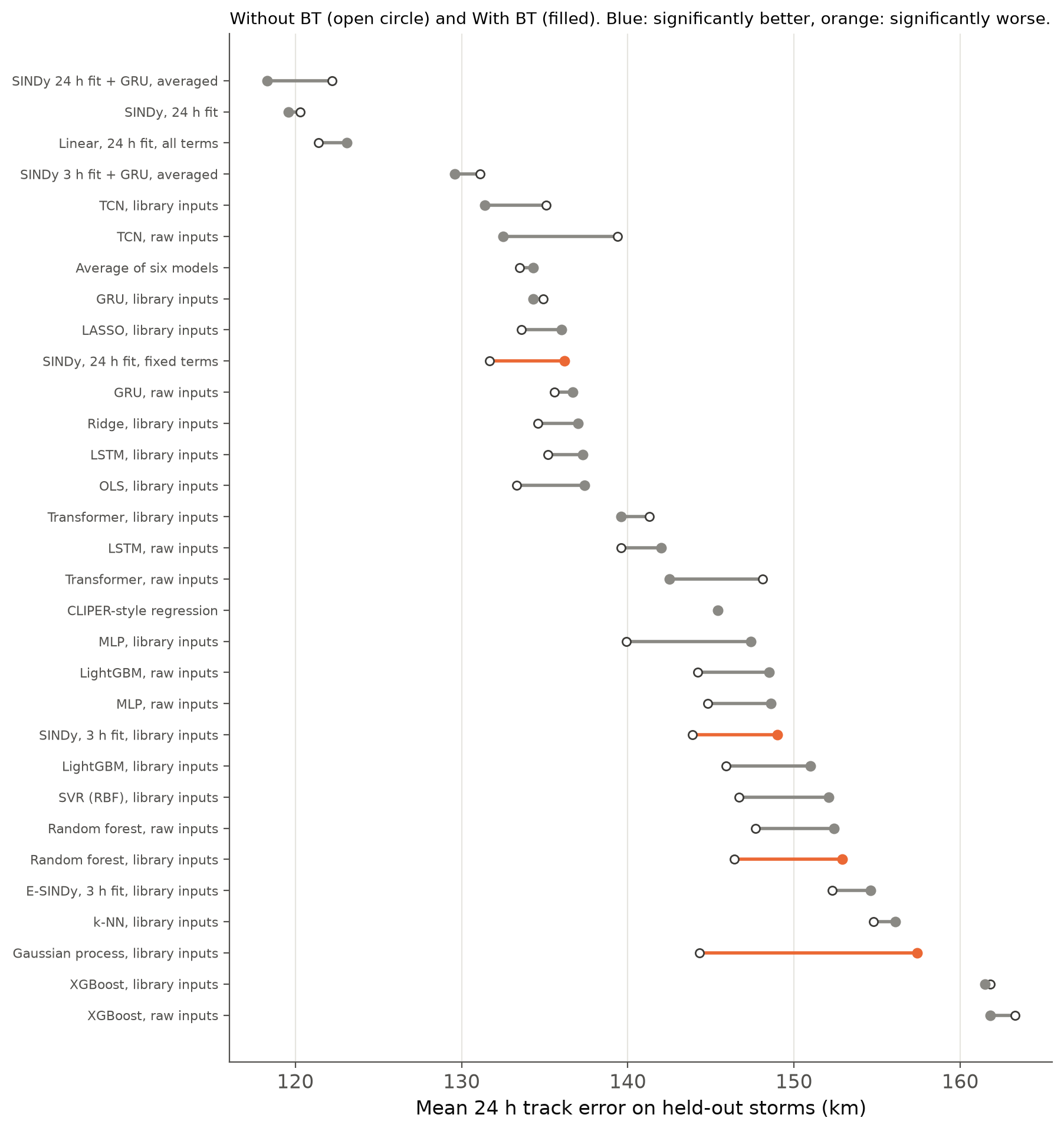}
  \caption{Mean 24\,h error without (open circles) and with (filled circles) the cloud-top brightness proxies. Orange segments mark a significant increase in error (paired storm bootstrap, 95\% CI). None of the models improve significantly.}
  \label{fig:bt}
\end{figure}

In our third test, we add the eight cloud-top brightness proxies from Section~\ref{sec:features} to the inputs. None of the models improve significantly (Fig.~\ref{fig:bt}). The error of rollout SINDy changes by less than $1\km$ (95\% CI: $-4$ to $+3\km$), while the error increases significantly for four models, namely one-step SINDy ($+5\km$), the fixed-terms model ($+4\km$), random forest ($+7\km$) and the GP ($+13\km$). Cloud-top brightness is probably more closely related to the intensity of a cyclone than to its motion. With only 26 storms to learn from, these inputs probably add noise instead of useful information.

\subsection{Operational Context}

\begin{figure}[t]
  \centering
  \includegraphics[width=\columnwidth]{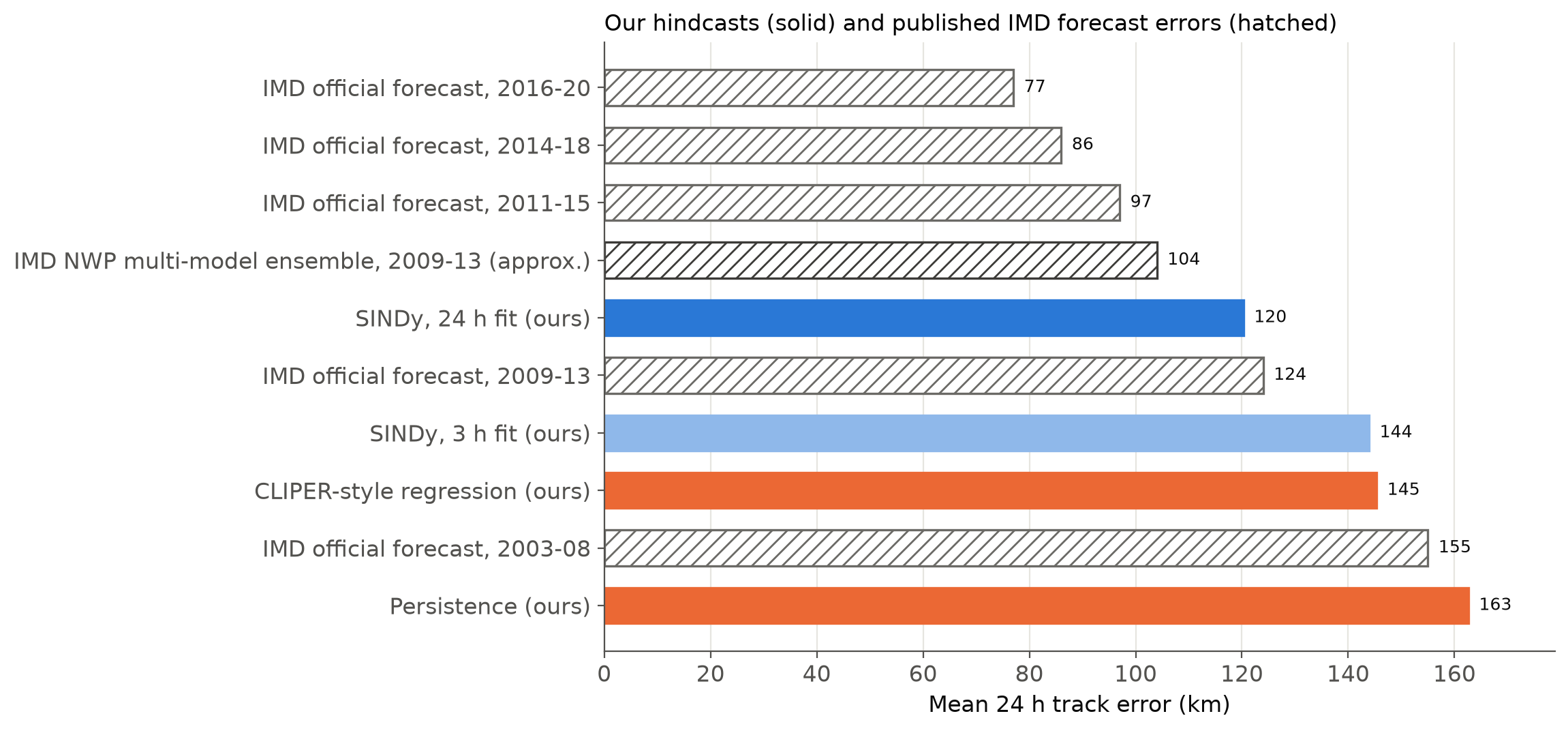}
  \caption{Mean 24\,h hindcast errors (solid) next to the published IMD operational errors (hatched). As the samples and initialisations are different, these values only provide context and are not a controlled comparison.}
  \label{fig:context}
\end{figure}

To put our results in context, Fig.~\ref{fig:context} shows our 24\,h hindcast errors next to the official track errors of the IMD \cite{mohapatra2013evaluation}. The IMD values are means over each period, weighted by the number of forecasts. They come down from $155\km$ in 2003 to 2008, to $124\km$ in 2009 to 2013, and $77\km$ in 2016 to 2020. The figure also shows an approximate value of $104\km$ for the guidance from the IMD NWP multi-model ensemble in 2009 to 2013, which Kotal and Bhattacharya \cite{kotal2021cps} report to be about 16\% more accurate than the official forecasts.

The error of rollout SINDy ($120\km$) is close to that of the official forecasts from 2009 to 2013. But this comparison favours SINDy. The IMD errors are for forecasts made in real time for all cyclonic storms (${\ge}34$\,kt), starting from operational analyses. Our errors are for perfect-prognosis hindcasts of 26 cyclones, starting from best-track positions.

\section{Discussion and Limitations}\label{sec:limitations}

One-step regression fits each 3\,h step independently, but a forecast iterates the model over eight steps. The one-step fit gives a large weight to the previous motion of the storm, and its biases add up over 24\,h. Rollout training gives more weight to the steering inputs, such as the zonal IR flow in the outer region and the meridional flows in both regions, which help in predicting changes in motion. The same training objective can also be applied to neural sequence models such as the GRU, but we have not tested this.

Given our findings, there are three main limitations to this work. The first is the perfect-prognosis setting. At the later steps of the rollout, the satellite inputs come from images observed up to 21\,h after the forecast begins, centred on the best track. These images would not be available in an operational setting, where the initial satellite flow has to either be held constant or be forecast as well. Hence, our errors overstate the skill of the models in real time, and not by the same amount for each model. Rollout training gives more weight to the satellite inputs and so possibly gains the most from this, while persistence and CLIPER do not use satellite data and gain nothing. To measure the skill in real time, the models have to be evaluated with the satellite inputs fixed at the start of the forecast.

The second limitation lies in our use of optical flow on uncalibrated 8-bit images that are 3\,h apart. This mixes the horizontal movement of clouds with the growth of convective clouds, at heights that we do not know. So, the removal of $S^{\mathrm{ir}}$ and $S^{\mathrm{wv}}$ only shows us that this particular proxy is weak, and is not a test of whether beta drift depends on shear. Such a test can be carried out using operational atmospheric motion vectors \cite{velden1997wv} or ERA5 winds \cite{zhong2024tcsindy}.

The third limitation is the size of our dataset. With only 26 storms, the statistical power is low, and the confidence intervals of the best models overlap. The uncertainty in the best-track positions and their rounding to $0.1^\circ$ also limit how low the 3\,h error can go. By including the Meteosat-8 IODC images from 2017 onwards, the number of storms can be increased.

\section{Conclusion}\label{sec:conclusion}

In this work, we fit a sparse model with 15 terms on Meteosat-7 images and IBTrACS positions through a differentiable 24\,h rollout. In perfect-prognosis LOCO hindcasts of 26 NIO cyclones, it has a mean 24\,h track error of $120\km$. It performs significantly better than all the models fitted on 3\,h steps, including deep ensembles, but is not significantly different from the rollout linear model. The largest steering term in the model is the zonal IR flow in the outer region, and neither the shear proxies nor the brightness proxies help in reducing its error. The improvement of $24\km$ over one-step SINDy comes from rollout training. As the next step, the model has to be tested with satellite inputs only from the time at which the forecast begins, in order to measure its skill in real time.

We have released our code, feature tables and benchmark results on GitHub at \url{https://github.com/Naimish240/TC-SINDy-NIO}. The cropped frames, optical-flow fields and processed feature tables are archived on Zenodo at \url{https://zenodo.org/records/25398476} \cite{tcsindynio_data}. The dataset contains modified EUMETSAT Meteosat data (2007 to 2016) from the EUMETSAT Data Centre, and is subject to the EUMETSAT Data Policy.

\bibliographystyle{IEEEtran}
\bibliography{references}

\end{document}